# Germanium photodetectors with record-high bandwidth–efficiency product for O-band and C-band optical receivers

TING XIA,[1,2,†] YISHENG JIN,[1,2,†] QIFAN WANG,[3] XIAO HU,[2,*] FENGXIN YU,[2] BAILE CHEN,[3] HAIWEN CAI,[2,4] AND WEI CHU[2,5]

[1] *College of Future Information Technology, Fudan University, Shanghai 200433, China*
[2] *Zhangjiang Laboratory, Shanghai 201210, China*
[3] *School of Information Science and Technology, ShanghaiTech University, Shanghai 201210, China*
[4] *caihw@zjlab.ac.cn*
[5] *chuwei@zjlab.ac.cn*
[†] *These authors contributed equally.*
[*] *hxhustoe@163.com*

**Abstract:** Germanium photodetectors (Ge-PDs) are essential components of high-speed silicon photonics (SiPh) systems. However, simultaneously achieving high bandwidth and responsivity under elevated photocurrent conditions remains a significant challenge. Here, we demonstrate a waveguide-integrated lateral Ge-PD fabricated using a 300-mm complementary metal-oxide-semiconductor (CMOS) compatible SiPh process, featuring joint optical and electrical optimization of the Ge absorption region and impedance-engineered electrode. The devices achieve average responsivities of 0.991 A/W in the O-band and 0.992 A/W in the C-band. Optical heterodyne measurements at a reverse bias of 3 V and a photocurrent of 0.5 mA yield 3-dB bandwidths of 170 GHz in the O-band and reaching 135 GHz in the C-band. Notably, the devices maintain bandwidths of 115 GHz at a photocurrent of 1.5 mA in the O-band and 125 GHz at 2 mA in the C-band. These results highlight the potential of the proposed Ge-PD architecture for next-generation high-speed optical receivers operating across both O-band and C-band.

## 1. Introduction

The rapid expansion of large-scale artificial intelligence (AI) models is driving demand for high-capacity, energy-efficient optical interconnects [1,2]. With compatible complementary metal-oxide-semiconductor (CMOS) fabrication and dense electronic-photonic integration, silicon photonics (SiPh) provides a scalable platform for these applications [3–6]. Germanium-on-silicon photodetectors (Ge-PDs) are essential components for high-speed optical receivers whose performance depends significantly on quantum efficiency, bandwidth, and high-speed operation at elevated photocurrents [7–9]. High quantum efficiency benefits receiver sensitivity and the optical power budget, while high bandwidth supports faster transmission; preserving bandwidth at increased photocurrents extends the usable operating range [8,10]. However, these characteristics are coupled theoretically: longer absorbers improve optical absorption but increase junction capacitance, whereas smaller absorption volumes can intensify carrier accumulation and electric-field screening at high photocurrents [11,12]. As optical transceiver research advances toward 400 Gbps per lane for 3.2 Tb/s IM/DD systems [13], balancing these requirements is increasingly important for next-generation optical receivers.

Engineering of carrier transport and electrical parasitic has enabled substantial progress in high-performance Ge-PDs [8,9,14,15]. Lischke et al. introduced a biconcave Ge-fin structure to shorten carrier transit paths, achieving a bandwidth of 265 GHz at a photocurrent of 1 mA, with a responsivity of 0.3 A/W at 1550 nm [16]. Through joint optimization of the polishing process and device geometry, Wang et al. demonstrated ultra-thin Ge-PDs with a bandwidth of 100 GHz and a responsivity of 1.05 A/W at 1550 nm on a 300-mm SiPh platform [11]. Zou et al. combined a compact lateral junction with inductive gain peaking, achieving 136 GHz bandwidth and 0.66 A/W responsivity at 1550 nm [17]. Complementary efforts have addressed high-power operation: Cao et al. demonstrated a side-coupled Ge/Si detector with a saturation photocurrent exceeding 19.5 mA and a bandwidth above 20 GHz at 10.2 mA [18], while Deng et al. employed distributed absorption cells and surrounding electrodes to achieve a saturation photocurrent of 40 mA and maintain 69 GHz bandwidth at 8 mA [12]. However, the highest-bandwidth devices exhibit relatively low quantum efficiencies, whereas designs optimized for high photocurrents provide lower bandwidths, leaving the combination of high quantum efficiency and bandwidths above 100 GHz at elevated photocurrents insufficiently demonstrated in these reports [11,12,16–18].

Here, we demonstrate lateral Ge-PDs for both the O- and C-bands on a 300-mm SiPh platform through joint optimization of the absorption region and impedance-engineered coplanar waveguide (CPW) electrode. The Ge geometry is selected to enhance the interaction between generating photocarrier and the electric field, while the CPW electrode provide inductive peaking to enhance the frequency response. At −1 V, the wafer-averaged responsivities are 0.991 A/W at O-band and 0.992 A/W at C-band, corresponding to on-chip-referenced quantum efficiencies of approximately 94% and 79%, respectively. The corresponding average dark currents measured at −3 V are 3.85 nA and 14.21 nA. At −3 V and a photocurrent of 0.5 mA, the O- and C-band devices respectively exhibit 3-dB bandwidths of 170 and 135 GHz by optical heterodyne measurements. The bandwidths remain 115 GHz at 1.5 mA in the O-band and 125 GHz at 2 mA in the C-band. Wafer-level DC measurements and RF characterization across multiple dies further support the consistency of the sampled devices. Together, these results demonstrate high quantum efficiency alongside high bandwidth at milliampere-level photocurrents in both wavelength bands. This combination provides a promising device platform for next-generation O- and C-band optical receivers, supporting high-baud-rate links with efficient optical-to-electrical conversion.

## 2. Device structure and simulations

### *2.1 Device structure*

Fig. 1(a) shows the structure of the proposed Ge-PD, including the Ge absorption region, lateral P and N regions, and metal contacts. The cross section in Fig. 1(b) shows the Ge region above the buried oxide (BOX) layer and silicon substrate. For the C-band and O-band devices, the length of the Ge absorption region is set to 36 and 18 μm respectively. On a 220 nm thick ridge waveguide, a 100 nm deep etching is performed to form a growth window for Ge absorption region. Using a direct epitaxial growth technique, the thickness of Ge was limited to 210 nm. For doping, a three-stage stepped doping method was employed, with the width of the middle intrinsic region set at 0.25 μm. Fig. 1(c) shows the fabricated 300-mm silicon photonics wafer.

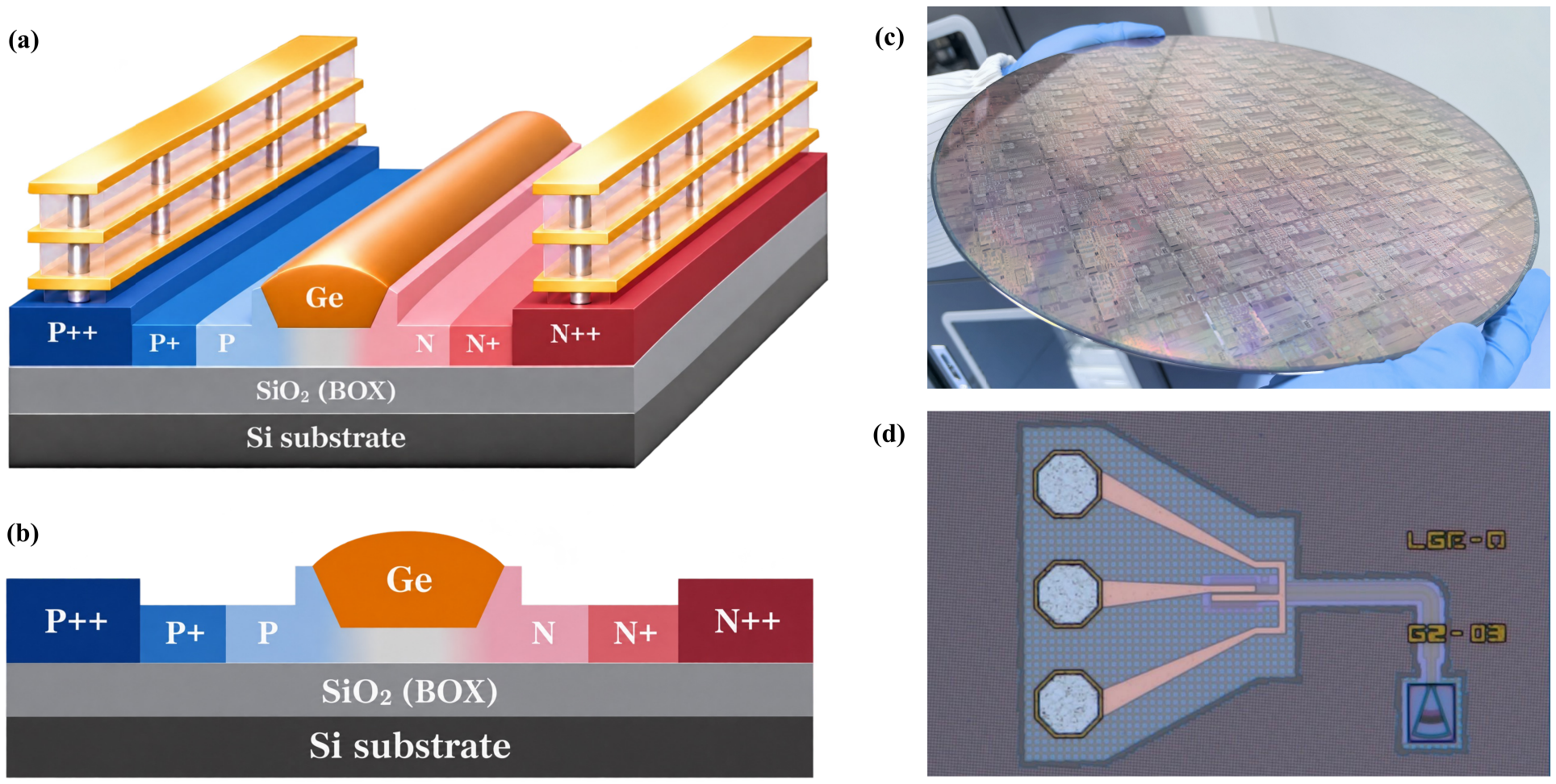

Fig. 1. Structure of proposed Ge-PDs. (a) Three-dimensional (3D) schematic of the proposed lateral Ge-PD. (b) Front view of the proposed Ge-PD. (c) Photograph of the fabricated wafer. (d) The layout of the Ge-PD.

## *2.2 Device simulations*

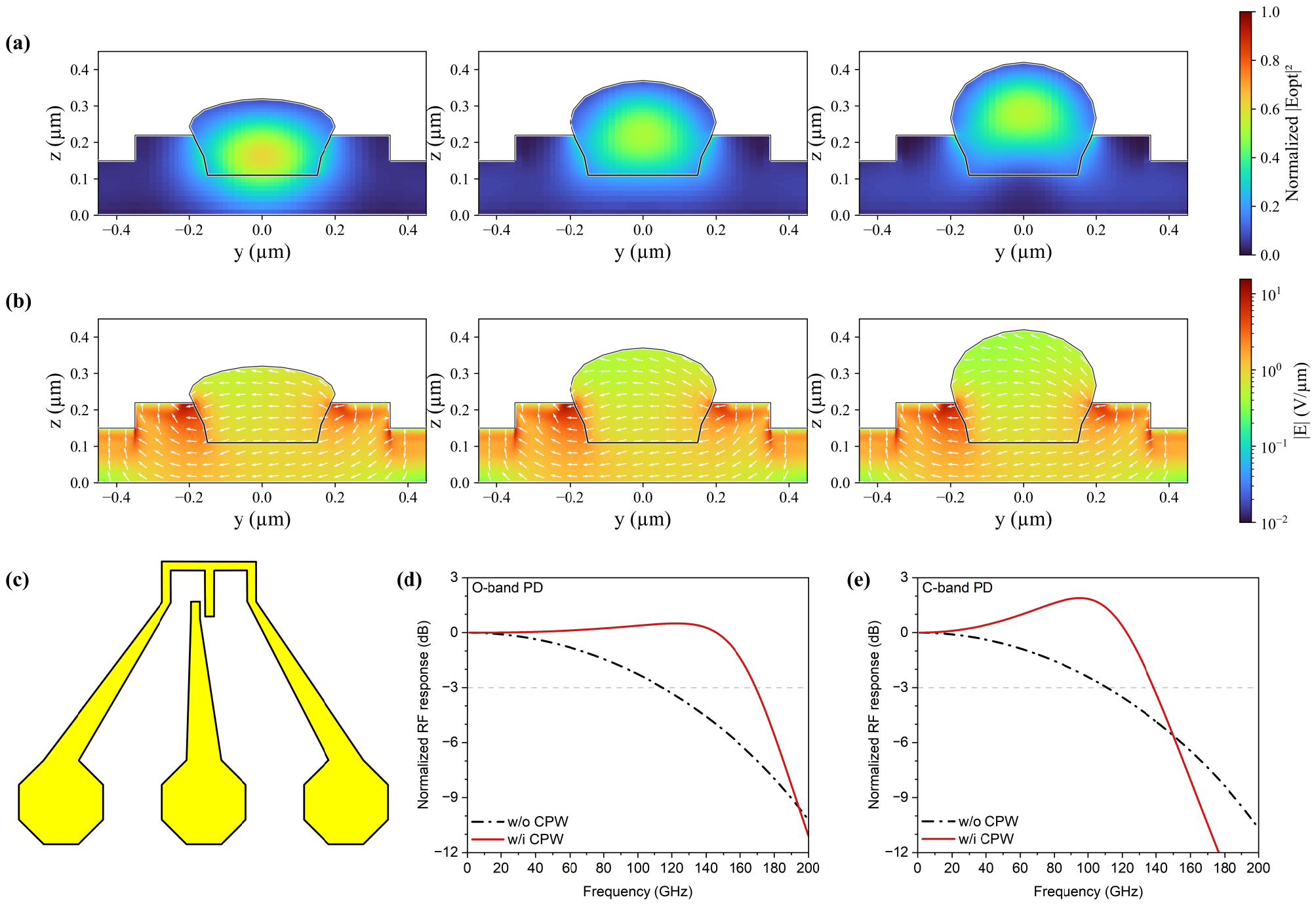

Fig. 2. Optical and electrical simulations of the Ge-PDs. (a) Optical power distribution of Ge-Si region. (b) Electrical field distribution of Ge-Si region under -3 V bias. (c) CPW electrode simulation infrastructure. (d) 3-dB bandwidth simulation results at O-band. (e) 3-dB bandwidth simulation results at C-band.

Taking C-band as example, Fig. 2(a) shows the normalized optical power intensity distributions for three devices with increasing height of Ge absorption region from 210 nm to 310 nm by 50 nm step. As Ge absorption region gradually gets thinner, it is observed that the center of optical power intensity gradually shifts downward. Furthermore, optical power intensity of the device with a thinner Ge absorption region also shows a more concentrated distribution with less leakage. The corresponding electric-field distributions are shown in Fig. 2(b), where arrows indicate the field direction. Since the distribution of carrier generation distribution and optical power intensity are proportional, to quantitatively describe the effect of the electric field on carriers in different structural devices, we define a weighted integral function:

$$\langle |E| \rangle_{\mathrm{G}} = \frac{\int_{\mathrm{Ge}} G\,(\mathbf{r})\,|E_{\mathrm{DC}}(\mathbf{r}, -3V)|\,dV}{\int_{\mathrm{Ge}} G\,(\mathbf{r})\,dV}$$

Here, $E_{\mathrm{DC}}$ and $G$ represent the electric field and carrier generation density. Therefore, $\langle |E| \rangle_{\mathrm{G}}$ can be understood as a weighted average electric field based on the generation of charge carriers. For the convenience of comparison, we take the average of the optical electric-field intensity distribution along the length:

$$\bar{G}(y,z) = \frac{1}{L}\int_{0}^{L} G\,(x,y,z)\,dx,$$

From we can define the field overlap index M：

$$M = \langle |E| \rangle_{\bar{\mathrm{G}}} = \frac{\int_{\mathrm{Ge}} \bar{G}\ |E|\, dA}{\int_{\mathrm{Ge}} \bar{G}\ dA}.$$

In order to directly describe the lateral transmission characteristic, a lateral field overlap index $M_{\mathrm{y}}$ can be defined as:

$$M_{\mathrm{y}} = \langle |E_{\mathrm{y}}| \rangle_{\bar{\mathrm{G}}} = \frac{\int_{\mathrm{Ge}} \bar{G}\ |E_{\mathrm{y}}|\, dA}{\int_{\mathrm{Ge}} \bar{G}\ dA}.$$

The results of the $M$ and $M_{\mathrm{y}}$ are showcased in Table. 1. It’s obvious that both total and lateral field overlap index are significantly increase when thickness of Ge region decreasing, indicating that the efficiency of the electric field in acting on charge carriers increases as the Ge absorption region becomes thinner, which enhances carrier transport efficiency and theoretically improve bandwidth.

**Table. 1. Total and lateral field overlap index.**

| Thickness of Ge Region | 210 nm | 260 nm | 310 nm |
| --- | --- | --- | --- |
| $M$ (V/μm) | 0.8819 | 0.8343 | 0.7666 |
| $M_{\mathrm{y}}$ (V/μm) | 0.7747 | 0.7232 | 0.6606 |

Fig. 2(c) and Fig. 2(d) compare the simulated normalized frequency responses of designs with a CPW (solid curves) and without a CPW (dashed curves). As shown in Fig. 2(c), the N++/P++ silicon contacts are connected to the top metal layer through multiple vias and metal interconnects, forming a CPW electrode with a ground-signal-ground (GSG) configuration. A 3D electromagnetic model incorporating the silicon substrate, BOX, multilayer metal interconnects, and top-layer CPW electrode was established using the commercial software ANSYS HFSS. The two-port S-parameters of the CPW electrode were extracted and subsequently incorporated into the PD equivalent circuit to evaluate the impact of the electrode on the radiofrequency (RF) response. The simulation results are presented in Figs. 2(d) and 2(e). By optimizing the CPW electrode, inductive peaking is achieved through the interaction between the electrode parasitic inductance and the PD junction capacitance. As a result, the 3-dB bandwidth increases from 115 to 169 GHz for the O-band PD and from 111 to 138 GHz for the C-band PD. Although both PDs employ nearly identical electrode structures, the C-band PD has a longer Ge absorption region and a larger junction capacitance. With comparable electrode inductance, the larger junction capacitance shifts the resonance frequency to lower frequencies and results in more pronounced peaking in the RF response.

## 3. Device Characteristics

### *3.1 DC characteristics*

Fig. 3(a) and 3(b) respectively show the measured responsivities of the O-band and C-band PDs, at the sampled wafer locations with 14 sampled dies for each band. Fig. 3(c) and 3(d) show the corresponding dark currents measured at a bias of −3 V. Values within the sampled die locations are expressed in A/W for responsivity and nA for dark current. The O-band devices exhibit an average responsivity of 0.991 A/W and a maximum of 1.05 A/W, while the C-band devices achieve an average responsivity of 0.992 A/W and a maximum of 1.02 A/W. At a reverse bias of −3 V, the average dark currents are respectively 3.85 and 14.21 nA for the O- and C-band devices, with corresponding minimum values of 3.2 and 12.0 nA.

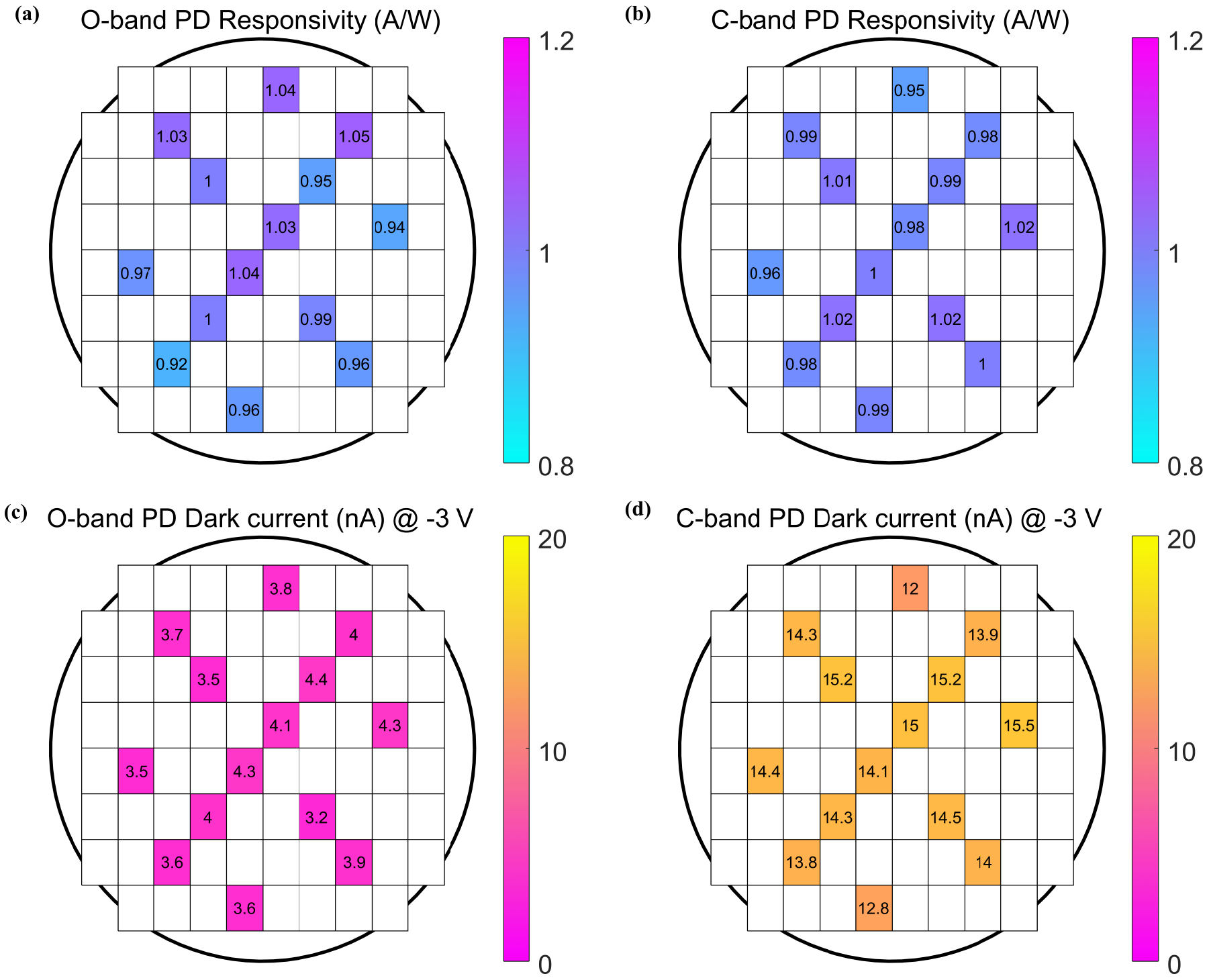

Fig. 3. Responsivity and dark current wafer maps of O-band and C-band PDs. (a) Responsivity wafer maps of O-band under -1V bias. (b) Responsivity wafer maps of C-band under -1V bias. (c) Dark current wafer maps of O-band under -3V bias. (d) Dark current wafer maps of C-band under -3V bias.

## *3.2 AC characteristics*

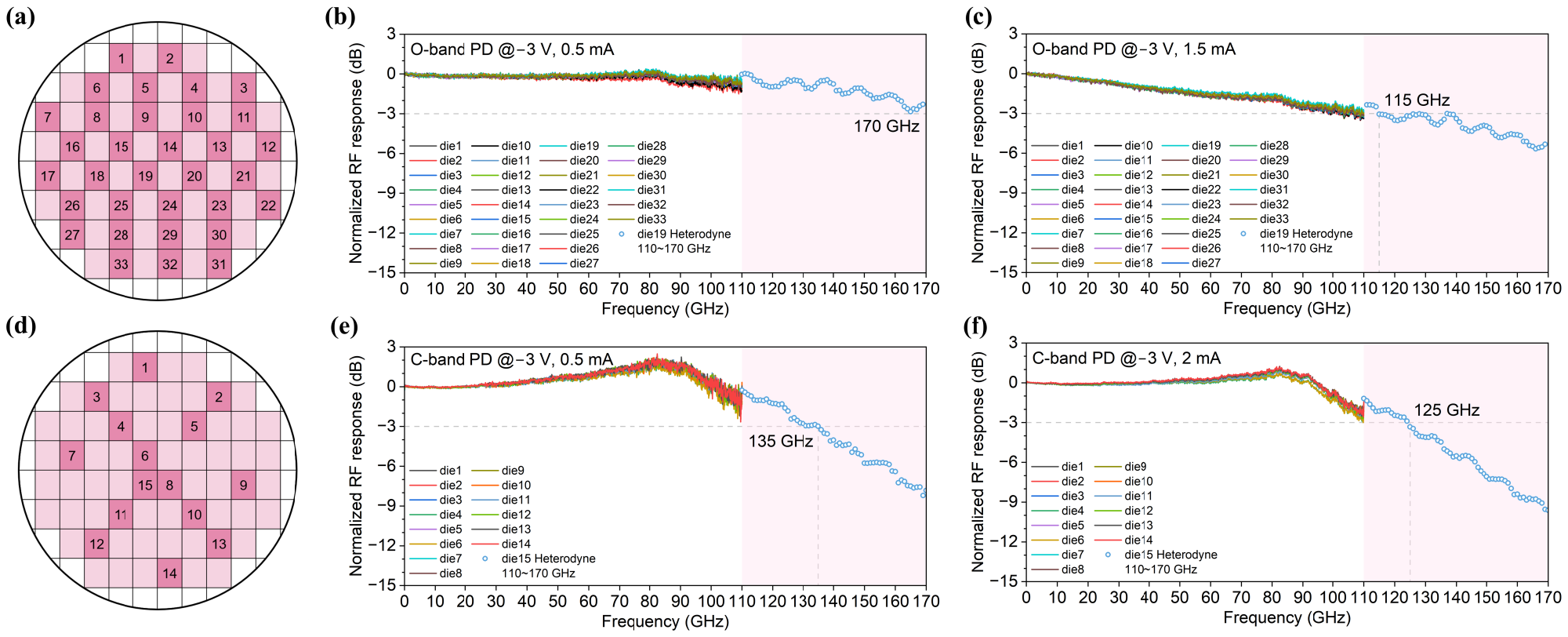

Fig. 4. Measured frequency responses. (a)The distributions of the measured dies for the O-band PDs. (b) O-band normalized RF response at -3 V bias and under 0.5 mA photocurrent. (c) O-band normalized RF response at -3 V bias and under 1.5 mA photocurrent. (d) The distributions of the measured dies for the C-band PDs. (e) C-band normalized RF response at -3 V bias and under 0.5 mA photocurrent. (f) C-band normalized RF response at -3 V bias and under 2 mA photocurrent.

The optoelectronic (OE) frequency response of the Ge-PD was characterized using two different methods depending on the frequency range (see Section S2 for the details).Wafer-level RF response measurements of the Ge-PDs were performed using an Lightwave component analyzer (LCA) over the 0-110 GHz range. The distributions of the measured dies for the O-band and C-band PDs are shown in Figs. 4(a) and 4(d), respectively. As shown in Figs. 4(b,c) and 4(e,f), both PDs exhibit less than 3 dB of RF response attenuation at 110 GHz under −3 V at different photocurrent levels. The RF responses show good consistency across different dies, demonstrating excellent wafer-level uniformity.

For the optical heterodyne measurements over the 110-170 GHz range, a single die near the wafer center was selected for both the O-band and C-band PDs, corresponding to die19 in Fig. 4(a) and die15 in Fig. 4(d). Periodic oscillations in the measured high-frequency responses may arise from impedance mismatch associated with reflections at the PD ports [19,20]. Although de-embedding the PD reflections could smooth the response curves, its impact on the extracted 3-dB bandwidths is relatively small [19]. The responses obtained using the two measurement methods generally agree near 110 GHz, with minor discontinuities potentially caused by differences in measurement conditions and experimental uncertainties. Furthermore, the measured RF responses in Figs. 4(b) and 4(e) agree well with the simulated results in Figs. 2(d) and 2(e).

At −3 V, the O-band PD achieves a 3-dB bandwidth of 170 GHz at 0.5 mA, limited by the maximum measurement frequency of the optical heterodyne setup, and 115 GHz at 1.5 mA. The 3-dB bandwidths of the C-band PD are 135 GHz and 125 GHz at 0.5 mA and 2 mA, respectively. These results demonstrate the excellent high-speed photodetection performance of the proposed Ge-PDs in both wavelength bands.

## 4. Discussion

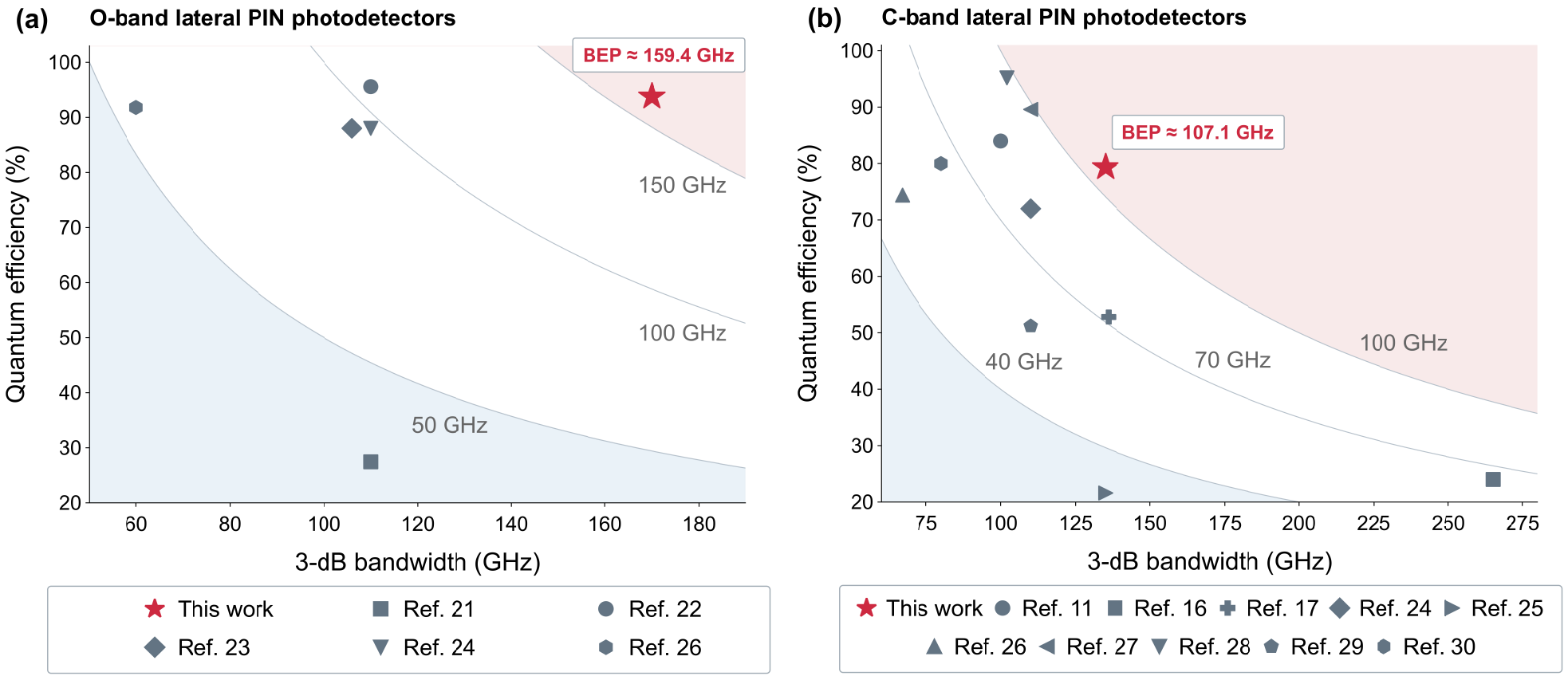

Fig. 5. Quantum efficiency versus 3-dB bandwidth for lateral PIN Ge-PDs in the (a) O-band and (b) C-band.

Fig. 5 benchmarks the bandwidth and quantum efficiency against representative lateral PIN Ge-PDs. The present O- and C-band devices exhibit quantum efficiencies of approximately 94% and 79%, calculated from the wafer-averaged responsivities, together with bandwidths of 170 GHz and 135 GHz at −3 V and 0.5 mA, respectively. The corresponding bandwidth-efficiency products (BEPs) are approximately 159.4 GHz and 107.1 GHz. Lischke et al. demonstrated the well-known 265-GHz Ge photodiode with a responsivity of 0.3 A/W at 1550 nm, corresponding to approximately 24% quantum efficiency; their 240 GHz device achieved 0.45 A/W and approximately 36% efficiency [16]. Although these devices provide higher bandwidths, the proposed C-band device achieves a higher BEP than their reported values of 63 and 86 GHz. Other representative results include 100 GHz with 1.05 A/W responsivity in the C-band [11], and 106 GHz with 0.93 A/W in the O-band [23]. A dual-band demonstration also reported 110 GHz bandwidth with 1.12 A/W responsivity at 1550 nm, corresponding to approximately 90% quantum efficiency [27]. The present devices extend the bandwidth while retaining high efficiency. Moreover, the 136 GHz Ge-PD reported by Zou et al. exhibits 0.66 A/W responsivity at 1550 nm, corresponding to approximately 53% efficiency [17], whereas the proposed C-band device achieves approximately 79% efficiency at a comparable bandwidth. In an earlier conference report, Zou et al. demonstrated 135 GHz bandwidth at −1 V using optical heterodyne measurements extending to 140 GHz, with an on-chip-referenced responsivity of 0.27 A/W at 1550 nm, corresponding to approximately 21.6% quantum efficiency and a BEP of 29.2 GHz [25]. High-current-oriented designs provide complementary examples: reported results include 67 GHz at 4 mA [31], >20 GHz at 10.2 mA with a saturation photocurrent exceeding 19.5 mA [18], and 69 GHz at 8 mA with a reported saturation photocurrent of 40 mA [12]. The proposed devices maintain 115 GHz at 1.5 mA in the O-band and 125 GHz at 2 mA in the C-band, highlighting high bandwidth at the tested operating currents. The wafer-level DC measurements and multi-die RF responses further support performance consistency across sampled wafer locations. Nevertheless, incomplete reporting of on-chip optical power or the photocurrent used for bandwidth measurements prevents a uniform literature comparison of power-handling capability.

The measured performance is consistent with the joint optimization of optical absorption, carrier transport, and electrode response. As discussed in Section 2, reducing the Ge thickness improves the overlap between photocarrier generation and the electric field, as quantified by the weighted field-overlap indices. The CPW electrode provides an additional design variable through inductive peaking arising from its interaction with the junction capacitance. Consequently, the active-region geometry and electrode parameters must be considered together. Among the structural parameter combinations investigated, the selected design provides a favorable optical and electrical balance while satisfying the fabrication constraints of the 300-mm CMOS SiPh platform. The resulting device performance therefore reflects coordinated optimization within a manufacturable structure.

These results support the potential of the proposed devices for next-generation high-baud-rate optical receivers. Previous demonstrations of 420 Gbps reception using a gain-peaked Ge-Si photodetector [30] and a 280 Gbps optical link integrating silicon micro ring modulators and Ge photodetectors on a 300-mm platform [32] illustrate the relevance of high-bandwidth Ge detectors to practical high-speed links. Research targeting 400-Gbps-per-lane operation for 3.2 Tb/s IM/DD transceivers further motivates efficient receivers that maintain high bandwidth over their intended photocurrent range [13].

## 5. Conclusion

We have demonstrated waveguide-integrated lateral Ge-PDs on a 300-mm SiPh platform through joint optimization of the absorption region and impedance-engineered CPW electrode. At −1 V, the wafer-averaged responsivities are 0.991 and 0.992 A/W in the O- and C-bands, corresponding to quantum efficiencies of approximately 94% and 79%, respectively. The average dark currents at −3 V are 3.85 and 14.21 nA. At −3 V and a photocurrent of 0.5 mA, the O- and C-band devices achieve 3-dB bandwidths of 170 and 135 GHz, respectively. The bandwidths remain 115 GHz at 1.5 mA in the O band and 125 GHz at 2 mA in the C band. These results demonstrate a balance among bandwidth, quantum efficiency, and high-speed operation at elevated photocurrents, supporting the potential of this platform for next-generation high-baud-rate optical receivers.

**Acknowledgment.** This work is supported by Zhangjiang laboratory.

**Disclosures.** The authors declare no conflicts of interests.

**Data availability.** Data underlying the results presented in this paper are available from the corresponding authors upon reasonable request.

**Supplemental document.** See Supplement 1 for supporting content.